\documentclass[conference]{IEEEtran}
\IEEEoverridecommandlockouts
\usepackage{cite}
\usepackage{amsmath,amssymb,amsfonts}
\usepackage{algorithmic}
\usepackage{graphicx}
\usepackage{textcomp}
\usepackage[table]{xcolor}
\usepackage{array,tabularx}
\usepackage[a4paper,top=19mm,bottom=43mm,left=13mm,right=13mm,columnsep=6.3mm]{geometry}
\usepackage{booktabs}

\def\BibTeX{{\rm B\kern-.05em{\sc i\kern-.025em b}\kern-.08em
    T\kern-.1667em\lower.7ex\hbox{E}\kern-.125emX}}

\begin{document}

\title{SHARE: A \underline{S}tage-Aware \underline{H}ybrid CAM \underline{A}ccelerator with \underline{R}edundancy \underline{E}xploitation for Hyperdimensional Computing}

\author{
\IEEEauthorblockN{
Tingting Gao\textsuperscript{1*},
Yuhan He\textsuperscript{1*},
Hao Ding\textsuperscript{2,4\textdagger},
Qifei Liu\textsuperscript{3},
Jiye Li\textsuperscript{2},
Rui Qiao\textsuperscript{1},
Siheng Lei\textsuperscript{1},
Xiantong Qiu\textsuperscript{2},\\
Li-Rong Zheng\textsuperscript{1,5},
Zhuo Zou\textsuperscript{1,5\textdagger}}
\IEEEauthorblockA{\textsuperscript{1}State Key Laboratory of Integrated Chips and Systems,
College of Future Information Technology, Fudan University \\
\textsuperscript{2}School of Integrated Circuits, Peking University \quad
\textsuperscript{3}National University of Singapore \\
\textsuperscript{4}Unigroup Guoxin Microelectronics Co., Ltd. \quad
\textsuperscript{5}Spiking-X (Shanghai) Co., Ltd. \\
\textsuperscript{\textdagger}Corresponding authors: dinghao@pku.edu.cn, zhuo@fudan.edu.cn}%
\thanks{\textsuperscript{*}Tingting Gao and Yuhan He contributed equally to this work.}%
\thanks{This work was supported in part by the National Natural Science Foundation of
China under Grant 62476062 and Grant 62504008 and in part by the Shanghai Pudong Science and Technology Development Fund under Grant PKX2025-D08.}%
\vspace{-1cm}
}

\maketitle

\AddToHookNext{shipout/foreground}{%
  \put(16mm,-262.2mm){\normalfont\footnotesize To appear at DATE 2027.}%
}

\begin{abstract}
Existing hyperdimensional computing (HDC) accelerators do not fully exploit the 
redundancy inherent in HDC operations. To 
address this limitation, we present SHARE, 
a stage-aware hybrid content-addressable memory 
(CAM) accelerator for HDC. SHARE 
combines six-transistor (6T) CAM for flexible processing 
with indium-zinc-oxide (IZO) thin-film-transistor (TFT)-based
four-transistor 
zero-capacitor (4T0C) CAM for compact, high-density storage.
We propose two strategies that exploit redundancy 
in HDC encoding and querying to reduce computational overhead.
Flip-bit-based binding pruning (FBP) tracks transitions across level hypervectors 
(HVs) with a flip HV and precomputes each basis HV fused with a reference level HV. 
It then derives encoded HVs by inverting only the changed bits, 
avoiding redundant encoding operations.
Majority-bit pruning (MBP) derives a shared majority reference HV and evaluates 
only class-specific deviations, 
reusing common Hamming distance (HD) contributions to reduce operations. 
Both methods are lossless and preserve exact results.
Evaluation using 22-nm CMOS logic and hybrid CAM macros shows that 
FBP reduces the average encoding binding operation count by 38.7\%
and the average encoding-stage energy by 38.7\%, while MBP reduces the 
average querying operation count and energy by 
35.9\% and 35.5\%, respectively, compared with prior work.
In end-to-end comparisons with CAMPRO, SHARE achieves up to 91.7\% 
lower inference energy and an 8.2$\times$ inference 
speedup across the evaluated tasks.
\end{abstract}


\section{Introduction}
\begin{figure}[t]
  \centering
  \includegraphics[width=\columnwidth]{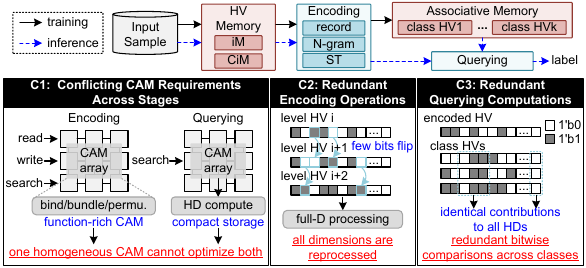}
  \caption{Overview of the HDC processing flow and key challenges.}
  \label{fig:fig1_intro}
  \vspace{-0.5cm}
\end{figure}

Hyperdimensional computing (HDC) has emerged as a promising brain-inspired
paradigm for edge intelligence~\cite{Kanerva2009HDC,Kleyko2023Survey}, enabling
applications ranging from biosignal classification~\cite{Rahimi2016Biosignal}
to continual on-device learning~\cite{Song2025CloHDnn,Huang2025SenHDC,Xu2026FSLHDnn}
through highly parallel operations, lightweight training,
and inherent robustness.
Fig.~\ref{fig:fig1_intro} outlines the HDC processing flow. The hypervector (HV)
memory stores initialized base HVs: item memory (iM) holds random basis HVs for
discrete symbols or feature positions, while continuous item memory (CiM) holds
correlated level HVs for quantized
values~\cite{Kanerva2009HDC,Karunaratne2020InMemoryHDC}. Encoding combines
selected HVs through binding, bundling, and permutation using record-based,
N-gram-based, or spatial-temporal (ST)
schemes~\cite{Karunaratne2020InMemoryHDC,He2026CAMPRO,Rahimi2016Biosignal}. During training, encoded
HVs of each class are bundled
into a class HV and stored in associative memory. During inference, querying
compares an encoded HV with all class HVs using Hamming distance (HD) to predict
the label. Dedicated HDC accelerators improve efficiency by tailoring their
datapaths to these bitwise HV operations. However, as highlighted in C1-C3 in
Fig.~\ref{fig:fig1_intro}, they still face three key challenges.

\textbf{C1: Conflicting CAM requirements across stages.}
Compared with conventional separate compute-memory
architectures~\cite{Montagna2018PULPHD,Khaleghi2021TinyHD,Datta2023HDBinaryCore,Isaka2024EcoFlexHDP}
and bitline-computation-based processing-in-memory
(PIM) architectures~\cite{Karunaratne2020InMemoryHDC,Liu2025ReRAMPIM,Kang2025MEMHD},
content-addressable memory (CAM)-based PIM reduces data movement while enabling
highly parallel intrinsic search without complex peripheral
circuitry~\cite{Halawani2021RRAMCAM,Thomann2023TCAMHDC,He2026CAMPRO}.
However, different stages of HDC impose conflicting requirements on
the CAM hardware. The encoding stage repeatedly accesses base HVs, writes
intermediate results, and performs associative processing. It
therefore requires a function-rich CAM that flexibly supports read, write, and
search operations. In contrast, the querying stage only compares an encoded HV
against the stored class HVs. Since class HVs remain unchanged during
querying, flexible write and update functions are unnecessary, allowing a
simplified CAM bit cell to reduce the area. Consequently, one
homogeneous CAM cannot optimize both stages, motivating a stage-aware hybrid
architecture that employs different CAM organizations according to their
respective strengths.

\textbf{C2: Redundant operations in encoding.}
Conventional encoding binds each feature's basis HV with the level HV
across all \(D\) dimensions. However,
adjacent level HVs differ in only a few bit positions, while all \(D\)
dimensions are reprocessed~\cite{Li2024CafeHD}. The resulting redundant
encoding operations and array activations increase overall encoding
energy and latency.
Existing techniques reduce encoding cost through multifold
approximation~\cite{Khaleghi2020SHEARer}, table-lookup-based
computation~\cite{Lu2025LUTHD}, structured Kronecker
factorization~\cite{Han2026MeshHD}, or bit-flip locality~\cite{Li2024CafeHD}, 
but do not prune unchanged dimensions.
 Thus, inter-level bit-transition locality 
 remains unexploited for lossless operation pruning.

\textbf{C3: Redundant querying computations.}
During inference, querying independently computes the HD between a query HV
and each of the \(k\) class HVs, requiring \(kD\) bitwise comparisons and
 \(kD\) accumulations, for \(2kD\) operations in total. 
 However, many dimensions exhibit repeated bit patterns across
class HVs, causing equivalent contributions to be computed multiple times.
Existing methods reduce querying cost through dynamic dimensional 
masking~\cite{Liu2025HyperDyn}, confidence-based early 
termination~\cite{Chen2024BitwiseEarlyTermination}, or two-phase bit pruning (TPBP) 
based on global pruning and pairwise clustering~\cite{He2026CAMPRO}. However, they 
do not fully exploit per-dimension class-bit distributions to reuse common HD
contributions, although classification depends only on relative HD ordering.

To address these challenges, we propose SHARE, a stage-aware hybrid CAM
accelerator that combines 6T CAM with compact 
indium-zinc-oxide (IZO) thin-film-transistor (TFT) 4T0C CAM.
SHARE maps each HDC stage to the CAM array that best matches
its processing and storage requirements, while exploiting redundancy in both
encoding and querying. The main contributions are summarized as follows:

\begin{figure}
  \centering
  \includegraphics[width=\columnwidth]{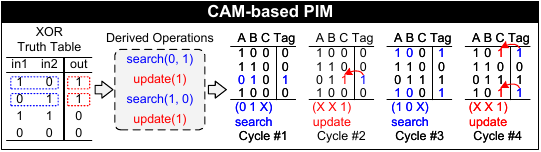}
  \caption{CAM-based PIM execution of an XOR operation.}
  \vspace{-0.6cm}
  \label{fig:fig2_campim}
\end{figure}

\begin{itemize}
\item We develop SHARE, a stage-aware hybrid CAM architecture that combines
6T CAM for flexible processing with IZO-TFT 4T0C CAM for compact, 
high-density storage. 
SHARE supports both training and inference using the complementary capabilities of
the two CAM arrays.

\item We propose flip-bit-based binding pruning (FBP), which reconstructs
encoded HVs from fused HVs and a level-dependent flip HV
to avoid redundant encoding operations.

\item We propose majority-bit pruning (MBP), which derives a shared majority 
reference HV and evaluates only class-specific deviations, 
reusing common HD contributions to reduce operations. 

\item We evaluate SHARE across five HDC workloads. FBP and MBP reduce encoding
and querying operation counts by 38.7\% and 35.9\%, respectively, and energy
by 38.7\% and 35.5\%, respectively. End-to-end comparisons
with CAMPRO show up to 91.7\% lower inference energy and up to
8.2$\times$ inference speedup across the evaluated tasks.
\end{itemize}

\begin{figure}[t]
  \centering
  \includegraphics[width=\columnwidth]{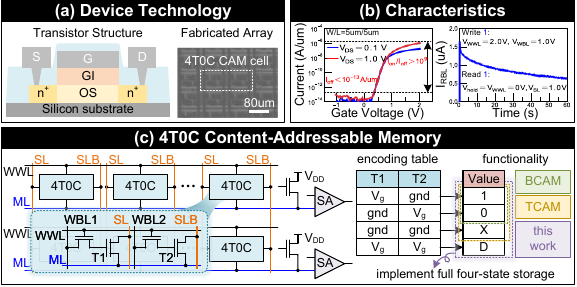}
  \caption{(a) IZO thin-film transistor (TFT) structure
  and fabricated 4T0C CAM array. (b) Measured transfer and retention
  characteristics. (c) 4T0C CAM organization and search functionality comparison.}
  \vspace{-0.5cm}
  \label{fig:fig3_4t0c}
\end{figure}

\section{HDC and CAM-based PIM}

This work adopts binary HVs $H\in\{0,1\}^{D}$, where $D$ is the HV
dimension. The core HDC operations are binding,
$H_{\mathrm{bind}}=H_1\oplus H_2$; bundling,
$H_{\mathrm{bundle}}=\operatorname{Maj}(H_1,\ldots,H_N)$; permutation,
$H_{\mathrm{perm}}=\rho^{k}(H)$; and Hamming distance,
$\operatorname{HD}(H_1,H_2)=|H_1\oplus H_2|$.
Here, $\operatorname{Maj}(\cdot)$ denotes bitwise majority over $N$ HVs,
$\rho^{k}(\cdot)$ denotes a circular shift by $k$ positions, and $|\cdot|$
counts the number of 1s.

CAM-based PIM accelerates HDC training and inference through massively
parallel in-memory operations, an approach also known as associative
processing~\cite{Caminal2021CAPE}. Computation is decomposed into sequences of parallel searches and
writes, allowing arithmetic and logical operations to be mapped from
predefined truth tables. During a search, each row compares the input key with
its stored data in parallel, and its match line (ML) indicates whether they
match. The ML results are captured in a tag register (TagReg), which selects
the rows for subsequent in-memory updates. Fig.~\ref{fig:fig2_campim}
illustrates XOR: each truth-table condition is searched, tagged, and followed
by the corresponding write~\cite{He2026CAMPRO,Caminal2021CAPE}.

CAM can be implemented using different cell technologies. Based on the
distinct processing characteristics of HDC stages, SHARE combines a 6T CAM
and a 4T0C CAM in a stage-aware hybrid architecture. The 6T CAM provides flexible storage for
frequently updated intermediate data. Its two access transistors are
independently driven by the left and right word lines (WLL and WLR)~\cite{He2026CAMPRO}. The cell
stores only binary states, while masking is controlled through the search
inputs.

In contrast, the oxide-semiconductor 4T0C CAM offers a simpler cell structure
and higher storage density~\cite{Ding2026IZO2T0C,Li2026Self}. 
Its device and circuit implementation is detailed
in Fig.~\ref{fig:fig3_4t0c}. We fabricated an IZO
TFT-based 4T0C CAM array, as shown in Fig.~\ref{fig:fig3_4t0c}~(a). 
The measurements in
Fig.~\ref{fig:fig3_4t0c}~(b) demonstrate a high on/off ratio, ultralow leakage,
and robust retention. The technology also supports 3-D integration to further
increase storage density, which is critical for data-intensive AI computing.
Fig.~\ref{fig:fig3_4t0c}~(c) combines two 2T0C storage
cells into one 4T0C CAM cell. The write word line (WWL) and write bit lines
(WBLs) program two storage nodes that control comparison transistors $T_1$
and $T_2$. Each row shares a sense amplifier (SA) for read and match sensing.
For a column-wise read, the search line (SL) of the selected 2T0C branch is
pulled low while the unselected SLs remain precharged. For a search, a key bit
and its complement are applied to SL and search line bar (SLB), respectively. 
One 4T0C cell can encode four states summarized in
Fig.~\ref{fig:fig3_4t0c}~(c): binary 0 and 1, don't-care (X), and don't-match
(D). States 0 and 1 perform binary comparison; X matches either search
value, whereas D matches neither. A binary CAM (BCAM) supports 0 and 1, a
conventional ternary CAM (TCAM) adds X, and the 4T0C CAM further adds D in the same cell.
This capability supports the packed deviation storage and in-array masking
used by MBP in Section~\ref{sec:mbp}.

\section{Overall Architecture}

\begin{figure}[t]
  \centering
  \includegraphics[width=\columnwidth]{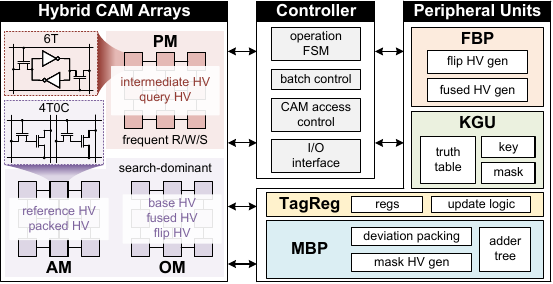}
  \caption{Hardware block diagram of SHARE.}
  \label{fig:fig4_arch}
  \vspace{-0.5cm}
\end{figure}

\subsection{System Overview}
Fig.~\ref{fig:fig4_arch} illustrates the overall architecture of SHARE, which
comprises hybrid CAM arrays, a controller, and peripheral units. The hybrid CAM
arrays combine 6T CAM for frequent memory accesses with 4T0C
CAM for the search-dominant operations. The controller
integrates an operation finite-state machine (FSM), batch control, CAM access
control, and an I/O interface to schedule operations, manage batched HV
processing, issue memory commands, and coordinate data transfers, while the
peripheral units support encoding and querying.

The hybrid CAM arrays are logically partitioned into operand memory (OM),
processing memory (PM), and associative memory (AM). OM stores the base HVs required for encoding; 
for FBP-enabled encoding, it instead stores precomputed fused HVs
and their corresponding flip HV. PM stores query
and intermediate HVs,
whereas AM stores a reference HV and packed deviation HVs.

Among the peripheral units, the FBP unit uses the precomputed flip
HV and fused HVs to reconstruct the required bound HV while avoiding redundant
full-width binding operations during encoding. The key generation unit (KGU) stores 
operation truth tables and generates the search keys and masks.
The tag register (TagReg) contains registers and update logic that
capture and merge intermediate match results. The MBP unit packs class deviations 
from
the shared reference, generates query-dependent mask HVs, and uses an adder
tree to accumulate partial results and reconstruct the relative class HDs.

\subsection{Stage-Aware Hybrid CAM Organization}
\begin{figure}[t]
  \centering
  \includegraphics[width=\columnwidth]{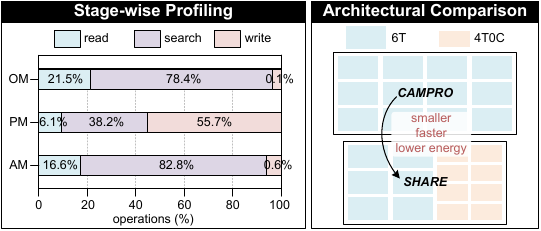}
  \caption{Average distribution of HV-level operations and 
  comparison between architectures.}
  \label{fig:fig5_statistics_operations}
  \vspace{-0.5cm}
\end{figure}

Fig.~\ref{fig:fig5_statistics_operations} profiles the average number of
HV-level read, write, and search operations during training and inference
across the evaluated datasets. It shows that searches dominate OM
and AM during training and inference, while PM frequently updates query
and intermediate HVs. SHARE maps OM and AM to dense 4T0C CAM with
column-wise reads and writes and row-wise searches. Programming a column
takes two phases, one for 0s and one for 1s. This cost is amortized over
queries because the FBP and MBP data are written only at initialization.
PM uses 6T CAM for row-wise reads and writes and column-wise searches.
Compared with the homogeneous CAM organization of prior work~\cite{He2026CAMPRO},
SHARE employs more specialized macro instances but reduces their aggregate area, providing
a favorable trade-off among macro count, area efficiency, and operational
flexibility.

\subsection{Training and Inference Execution}
\begin{figure}[t]
  \centering
  \includegraphics[width=\columnwidth]{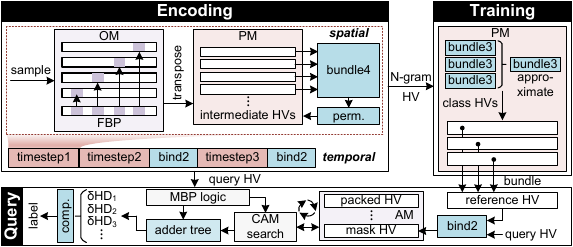}
  \caption{Processing flow of EMG-based hand-gesture recognition in SHARE.}
  \label{fig:fig6_flow}
  \vspace{-0.5cm}
\end{figure}

Fig.~\ref{fig:fig6_flow} illustrates EMG hand-gesture recognition in SHARE,
combining record-based encoding across four channels at each timestep with
N-gram encoding over \(N=3\) consecutive timesteps.
At each timestep, OM supplies fused HVs and flip HV for
the four quantized channels. KGU derives the bind2 and bundle4 search keys and
masks from stored truth tables, while FBP reconstructs each channel result.
Bundle4 then combines the four channel
results into a timestep HV. The three timestep HVs are circularly shifted by
their corresponding offsets and combined to
produce the N-gram HV. When the HV dimension exceeds the datapath width, 
SHARE partitions each input HV into batches and processes the same dimension 
range across all input HVs before advancing to the next batch. 
The off-chip loads can be pipelined with computation.

During training, approximate bundling forms class HVs from their N-gram
HVs~\cite{He2026CAMPRO}. MBP derives the majority reference HV, deviation HVs, and
deviation counts, and stores the reference HV and packed deviation HVs in AM. During
inference, the same encoding flow produces a query HV, and MBP searches AM to
determine its label.

\section{Flip-Bit-Based Binding Pruning}
\label{sec:fbp}

\subsection{Redundancy-Aware Binding Transformation}
\label{subsec:fbp_transformation}

\begin{figure}[t]
  \centering
  \includegraphics[width=\columnwidth]{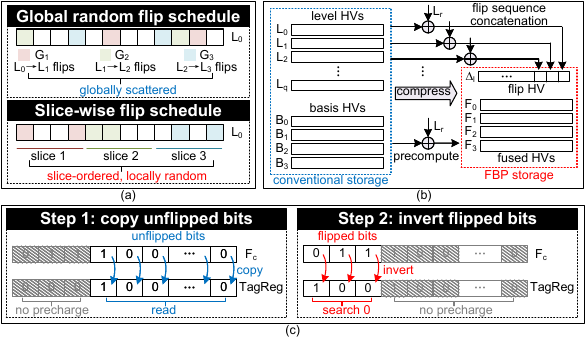}
  \caption{Overview of FBP. (a) A slice-ordered, locally random flip schedule
for level HV generation. (b) Fused HVs and flip HV replace
basis and level HVs. (c) Execution of FBP on the 4T0C CAM array.}
  \label{fig:fig7_fbp}
  \vspace{-0.5cm}
\end{figure}

In ST encoding, a sample from channel $c$ with  
level $\ell$ is represented by binding its corresponding basis HV $B_c$ with
level HV $L_\ell$: $F_{c,\ell}=B_c\oplus L_\ell$, where $F_{c,\ell}$ denotes the 
resulting bound HV. 
When mapped onto a CAM array, binding is implemented as two
full-width search cycles using the global search keys 01 and 10, 
respectively, with all MLs precharged and evaluated in both cycles.
FBP exploits the structured relationships among level HVs generated by CiM, 
adopting the slice-ordered yet locally random bit flip schedule illustrated 
in Fig.~\ref{fig:fig7_fbp}~(a)~\cite{Li2024CafeHD}. Specifically, the $D$ dimensions of
the initial level HV $L_0$ are partitioned into $m$ slices of equal size. 
Subsequent level HVs are generated by randomly flipping selected bits within one slice at a
time. For example, when generating $L_1$ from $L_0$ and $L_2$ from $L_1$,
bits are flipped only within the first and second slices, respectively. 

FBP profiles the occurrence frequency of each level HV in the dataset and
selects a reference level HV $L_r$ that minimizes the expected number of required bit flips. 
For each $L_\ell$, the flip mask $\Delta_\ell=L_\ell\oplus L_r$ records the bitwise differences from 
$L_r$, such that $L_\ell=L_r\oplus\Delta_\ell$. SHARE then precomputes fused HV $F_{c,r}=B_c\oplus L_r$. 
Substituting the level HV relationship into the binding operation gives
$F_{c,\ell}=B_c\oplus L_\ell=B_c\oplus(L_r\oplus\Delta_\ell)
=(B_c\oplus L_r)\oplus\Delta_\ell=F_{c,r}\oplus\Delta_\ell$.

Since XOR with 0 preserves a bit whereas XOR with 1 inverts it, $F_{c,\ell}[i]$ takes the value $F_{c,r}[i]$ when $\Delta_\ell[i]=0$ and the inverted value of $F_{c,r}[i]$ when $\Delta_\ell[i]=1$. 
Consequently, FBP replaces the two full-width search cycles used for conventional
encoding binding with a selective read of 
$F_{c,r}[i]$ and an inversion search confined to the flipped bits, 
while preserving the exact binding result.

\begin{figure*}[t]
  \centering
  \includegraphics[width=\textwidth]{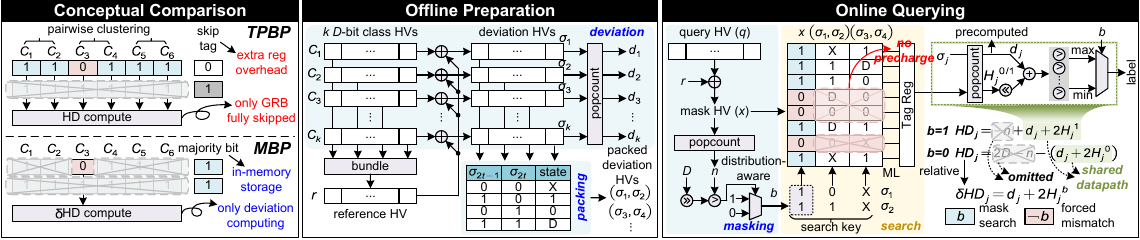}
  \caption{Overview of MBP: comparison with TPBP (left), offline generation and four-state packing (center), and online masked search with $\delta HD$ ranking (right).}
  \label{fig:fig8_mbp}
  \vspace{-0.5cm}
\end{figure*}

\subsection{Pruned Execution on 4T0C CAM}

FBP maps the above transformation using the read and search operations of the 4T0C
CAM array. As shown in Fig.~\ref{fig:fig7_fbp}~(b), rather than storing basis HVs and
level HVs, FBP stores the precomputed $F_{c,r}$ for each channel,
together with a flip HV that records the bit positions flipped between consecutive levels. 

For an input sample, FBP first selects the corresponding $F_{c,r}$ and retrieves the flip slices 
associated with $\ell$ from the flip HV to construct $\Delta_\ell$. As shown in Fig.~\ref{fig:fig7_fbp}~(c), 
the TagReg is first initialized to zero. 
In Step 1, only the MLs corresponding to unflipped positions ($\Delta_\ell[i]=0$) are precharged. 
A selective read copies the corresponding bits of $F_{c,r}$ into the TagReg, 
while the entries at flipped positions remain zero. 
In Step 2, only the MLs corresponding to flipped positions ($\Delta_\ell[i]=1$) are precharged, 
and a search for 0 is performed. 
The search results update TagReg via bitwise OR. After both steps, the TagReg
contains the target $F_{c,\ell}$.
For encoding binding operations without an exploitable flip relationship, SHARE falls back to conventional bind2 execution. 

Overall, FBP reduces operand storage by replacing stored basis HVs and level HVs with $F_{c,r}$ and a flip HV. Meanwhile, the frequency based selection of $L_r$ minimizes the expected number of required bit flips, and selective ML activation avoids redundant evaluations in each reconstruction step, thereby reducing overall encoding energy and latency.

\section{Majority-Bit Pruning}
\label{sec:mbp}

\subsection{Cross-Class Querying Redundancy}
As shown in Fig.~\ref{fig:fig8_mbp},
conventional bit pruning (BP) skips only global redundant bits (GRB)~\cite{Antonio2022RedundancyPruning}. 
Two-phase bit pruning (TPBP) further organizes the class HVs into pairs, but the
pairwise-redundant positions skipped in its first phase are revisited in the
second phase~\cite{He2026CAMPRO}. Consequently, only GRB are removed throughout
the complete query, leaving the redundancy captured by the
per-dimension bit distribution underexploited. MBP instead exploits this
distribution to eliminate redundant operations. Moreover, MBP performs the
remaining matching in memory without dedicated peripheral skip-tag registers,
thereby reducing register overhead and simplifying relative HD computation.

\subsection{Reference Generation and Distance Reconstruction}
As shown in Fig.~\ref{fig:fig8_mbp}, SHARE uses approximate bundling to form a shared 
reference HV (r) from the $k$ class HVs~\cite{He2026CAMPRO}. 
Across the evaluated datasets, this approximation preserves accuracy.
For each class $C_j$, the deviation HV $\sigma_j=r\oplus C_j$ identifies the bits that
differ from $r$, and its deviation count $d_j=|\sigma_j|$ is precomputed. The
deviation HVs are then pairwise packed and stored in AM with $r$, replacing the
original class HVs.

For each query HV $q$, SHARE computes the mask HV $x=q\oplus r$ and
$n=|x|$ once. With $m_j=|x\land\sigma_j|$, the class distance is
$\operatorname{HD}_j=|x\oplus\sigma_j|=n+d_j-2m_j$. Therefore, only $m_j$
requires query-dependent processing, while positions with
$\sigma_j[i]=0$ are skipped and the common term $n$ can be omitted during
ranking. Choosing $r$ by bitwise majority minimizes the class-specific work to
$\operatorname{Ops}_{\mathrm{MBP}}=\sum_j d_j=\sum_i\min(a_i,k-a_i)$, where
$a_i$ is the number of class HVs containing 1 at dimension $i$.
As the number of classes grows, MBP can skip more operations per query in dimensions 
where bit values remain skewed across classes, supporting its scalability.

\subsection{In-Array Execution on 4T0C CAM}
As shown in Fig.~\ref{fig:fig8_mbp}, AM stores the packed deviation HVs
column-wise and evaluates them directly in the 4T0C CAM array. Each four-state
cell packs two class deviations: (0,0), (1,0), (0,1), and (1,1) are
mapped to X, 1, 0, and D, respectively. Search keys 0 and 1 select the two
classes, while D mismatches both keys. This packing reduces the number of
class-storage columns from $k$ to $\lceil k/2\rceil$; for odd $k$, an all-zero
deviation HV is appended as the unused partner.

For each query, two searches on the reference HV $r$ and query HV $q$ generate
the mask HV $x=q\oplus r$, which is shared by all class searches. A
distribution-aware selector determines the search polarity $b$, and the mask
bits dynamically enable only the MLs contributing to that polarity. Both the
6T and 4T0C CAM arrays support selective precharge: disabled MLs are not
precharged and therefore avoid charge-discharge transitions, while the
query-dependent mask further reduces the number of toggled MLs.

Each class is then evaluated by one search of its packed deviation column. The
TagReg captures the match result, and the adder combines its popcount with the
precomputed deviation count $d_j$ to form the relative class HD; terms
shared by all classes are omitted before label selection. Because the XOR with
$r$ is absorbed into $\sigma_j$ offline, MBP avoids peripheral registers
and reduces each class evaluation from two searches to one, reducing the latency of querying.

\section{Evaluation}
\label{sec:evaluation}

\subsection{Experimental Setup}
We evaluate SHARE against representative state-of-the-art HDC accelerators,
including CAMPRO~\cite{He2026CAMPRO} and HyDra~\cite{Nayan2025HyDra}.
These baselines span conventional CMOS CAM-based and emerging-device-based
PIM architectures. We evaluate five
representative tasks \cite{He2026CAMPRO}: EMG-based hand-gesture recognition, language classification,
handwritten digit recognition on MNIST, 
image classification on CIFAR-10, and chemical compound classification on MUTAG.

\begin{figure}[t]
  \centering
  \includegraphics[width=\columnwidth]{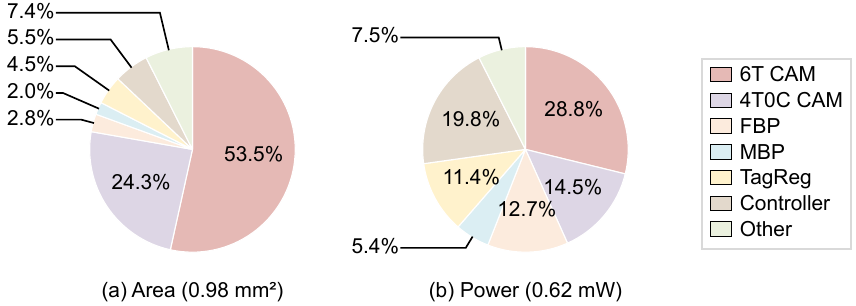}
  \caption{The area and power breakdowns of SHARE.}
  \label{fig:fig9_breakdown}
  \vspace{-0.5cm}
\end{figure}

SHARE is evaluated using a hybrid implementation comprising 22-nm CMOS logic,
a 6T CAM macro, and an IZO-TFT 4T0C CAM macro. The 6T CAM is designed in
Cadence Virtuoso using a 22-nm CMOS process design kit (PDK). For the 4T0C CAM,
an IZO device model based on fabricated 5-$\mu$m devices
(Fig.~\ref{fig:fig3_4t0c}) is scaled to the dimensions targeted for integration
with the 22-nm CMOS implementation. The two macros are then characterized at
the circuit level in Cadence Spectre to extract their timing and power models,
which are incorporated as black-box modules into the synthesis flow. The
remaining logic is implemented using 22-nm CMOS
standard cells. Functional simulation is performed using Synopsys VCS,
while synthesis and power analysis are conducted using Synopsys Design
Compiler and PrimeTime, respectively. The CMOS logic is evaluated at
250~MHz with a 0.9-V supply under the TT process corner
at room temperature.

\begin{table}[t]
\centering
\caption{SHARE system configuration.}
\label{tab:system_configuration}
\footnotesize
\renewcommand{\arraystretch}{1.15}
\setlength{\tabcolsep}{3pt}
\begin{tabularx}{\columnwidth}{@{}>{\raggedright\arraybackslash}p{18mm}>{\raggedright\arraybackslash}X@{}}
\toprule
\textbf{Item} & \textbf{Configuration} \\
\midrule
HV & 2048-bit HV per batch \\
6T CAM & 64$\times$64-bit macro, 96 macros (all for PM),
0.47~$\mu$m\textsuperscript{2}/bit, 0.29~fJ/bit/search \\
4T0C CAM & 64$\times$32-bit macro, 192 macros (64 for OM and 128 for AM),
0.19~$\mu$m\textsuperscript{2}/bit, 0.35~fJ/bit/search \\
Truth table & bind2, bundle3, and bundle4: 50 bits \\
TagReg & 9$\times$2048-bit register banks \\
\bottomrule
\end{tabularx}
\vspace{-0.5cm}
\end{table}

\begin{table}[!t]
\centering
\caption{Comparison of HDC Hardware.}
\label{tab:e2e_comparison}
\begingroup
\fontsize{6.5}{7.8}\selectfont
\setlength{\tabcolsep}{2pt}
\renewcommand{\arraystretch}{1.2}
\newcommand{\eecell}[1]{\raisebox{0pt}[\dimexpr\height+2pt\relax][\dimexpr\depth+2pt\relax]{\begin{tabular}[c]{@{}c@{}}#1\end{tabular}}}
\resizebox{\columnwidth}{!}{%
\begin{tabular}{|>{\columncolor[HTML]{C0C0C0}\bfseries}c|c|c|>{\bfseries}c|}
\hline
\rowcolor[HTML]{C0C0C0}
Work & \textbf{\mbox{CAMPRO~\cite{He2026CAMPRO}}} &
\textbf{\mbox{HyDra~\cite{Nayan2025HyDra}}} & SHARE \\
\hline
Technology & 22-nm CMOS & \eecell{7-nm CMOS\\+ SOT-MTJ} &
\eecell{22-nm CMOS\\+ IZO-TFT} \\
\hline
Memory & 6T CAM & SOT-CAM &
\eecell{6T CAM\\+ 4T0C CAM} \\
\hline
Encoding method & N/A & N/A & FBP \\
\hline
Querying method & TPBP & \eecell{Current-mode sensing} & MBP \\
\hline
\eecell{Energy\smash{$^\ddagger$}\\(nJ)} &
\eecell{EMG$^*$: 0.069 / 0.060\\MNIST: 16.7 / 34.4\\MUTAG: 0.6226 / 0.2449\\CIFAR-10: 69.3 / 23.5\\Language: 1.5 / 3.55} &
\eecell{EMG$^*$: / 338\\MNIST: / 340\\ISOLET: / 367\\Language: / 114} &
\eecell{EMG$^*$: 0.0251 / 0.0240\\MNIST: 2.81 / 2.84\\MUTAG: 0.272 / 0.276\\CIFAR-10: 11.5 / 11.6\\Language: 2.27$^\dagger$ / 3.09} \\
\hline
\eecell{Latency\smash{$^\ddagger$}\\($\mu$s)} &
\eecell{EMG$^*$: 0.105 / 1.6\\MNIST: 317.6 / 131.5\\MUTAG: 0.71 / 1.24\\CIFAR-10: 3,960 / 3,970\\Language: 2.11 / 3.57} &
\eecell{EMG$^*$: / 9.9\\MNIST: / 10.0\\ISOLET: / 1.1\\Language: / 3.3} &
\eecell{EMG$^*$: 0.0826 / 0.196\\MNIST: 48.4 / 49.1\\MUTAG: 0.28 / 0.29\\CIFAR-10: 687.1 / 689.6\\Language: 1.20$^\dagger$ / 1.68} \\
\hline
\end{tabular}%
}
\par\smallskip
\parbox{\columnwidth}{\smash{$^\ddagger$}~Paired values denote training/inference.\\
$^*$~EMG training energy and
training/inference latencies are reported per trigram, whereas inference
energy is reported per channel per sample. HyDra reports results per inference query.\\
$^\dagger$~Language training energy and latency are reported per
sentence.}
\endgroup
\vspace{-0.5cm}
\end{table}

\subsection{Hardware Performance}
As shown in Fig.~\ref{fig:fig9_breakdown}, SHARE occupies 0.98~mm\textsuperscript{2} and consumes
0.62~mW on average across the five datasets. The 6T CAM dominates the area at
53.5\%, whereas the 4T0C CAM takes only 24.3\%, less than half the 6T area
despite holding both OM and AM. The remaining 22.2\% is digital logic. In terms
of power, the 6T CAM consumes 28.8\% and the 4T0C CAM 14.5\%, with the rest
consumed by digital logic. 
Table~\ref{tab:system_configuration} summarizes the system configuration of SHARE.

\subsection{End-to-End Comparison with State-of-the-Art}
Table~\ref{tab:e2e_comparison} provides an end-to-end comparison of SHARE
with prior HDC accelerators~\cite{He2026CAMPRO,Nayan2025HyDra}.
SHARE supports record-based, N-gram, and spatial-temporal encoding and is
evaluated across diverse datasets, demonstrating its applicability to
different HDC workloads. SHARE supports the same HV dimensionality and
maintains the same algorithmic accuracy as~\cite{He2026CAMPRO}, since both
proposed strategies are lossless.

For MNIST, SHARE consumes 2.81/2.84~nJ for training/inference, achieving
5.9$\times$/12.1$\times$ reductions in energy consumption
over~\cite{He2026CAMPRO}. Its corresponding latencies are
48.4/49.1~$\mu$s, providing 6.6$\times$/2.7$\times$ speedups.
On the larger CIFAR-10 dataset, SHARE reduces training/inference energy by
6.0$\times$/2.0$\times$ and achieves an approximately
5.8$\times$ speedup in both phases, demonstrating its scalability to
longer encoding sequences. For MUTAG, SHARE reduces training energy by
2.3$\times$, although its inference energy is 1.13$\times$ higher
than that reported in~\cite{He2026CAMPRO}. Nevertheless, its training and
inference latencies are improved by 2.5$\times$ and 4.3$\times$,
respectively. SHARE also achieves inference speedups of 8.2$\times$ on
EMG and 2.1$\times$ on Language.

Compared with~\cite{Nayan2025HyDra}, SHARE reduces MNIST inference energy from 340 to 2.84~nJ, while reporting a higher latency.
On Language, SHARE reduces inference energy from 114 to 3.09~nJ 
and latency from 3.3 to 1.68~\(\mu\)s.
HyDra benefits from 7-nm SOT-CAM with parallel current-mode sensing and approximate binary-HV optimizations, whereas SHARE performs lossless processing at 22 nm.

\subsection{Performance Benefits of FBP and MBP}

\begin{figure}[t]
  \centering
  \includegraphics[width=\columnwidth]{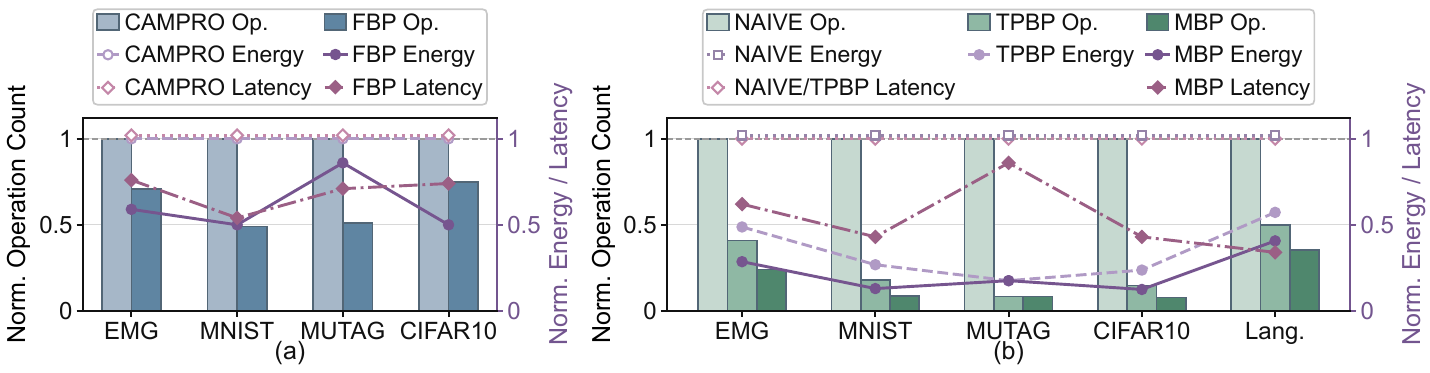}
  \caption{
  Normalized comparison of (a) encoding binding operation count and encoding-stage energy and latency with FBP, and (b) querying operation count, energy, and latency with MBP.}
  \label{fig:fig10_fbpmbpimprove}
\end{figure}

\begin{figure}[t]
  \centering
  \includegraphics[width=0.8\columnwidth]{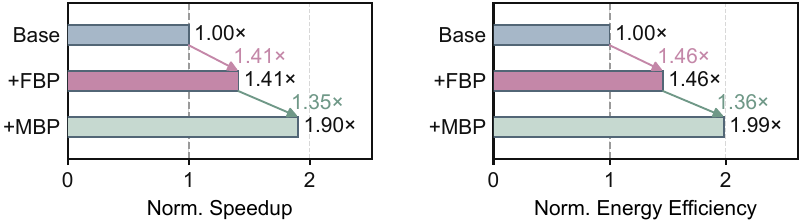}
  \caption{The ablation study of inference process.}
  \label{fig:fig11_ablation}
  \vspace{-0.5cm}
\end{figure}

 Fig.~\ref{fig:fig10_fbpmbpimprove} summarizes the improvements of FBP and MBP. 
 As shown in Fig.~\ref{fig:fig10_fbpmbpimprove}~(a), FBP reduces the average encoding binding operation count by 1.63$\times$ and the average encoding energy by 1.63$\times$, while accelerating the encoding stage by 1.45$\times$.
As shown in Fig.~\ref{fig:fig10_fbpmbpimprove}~(b), compared with full-dimension HD computing (NAIVE), MBP achieves 5.92$\times$ and 4.46$\times$ reductions in average operation count and energy consumption, respectively, together with a 1.87$\times$ speedup. Compared with TPBP, MBP further reduces the operation count and energy consumption by 1.56$\times$ and 1.55$\times$, respectively. On MUTAG, MBP provides no further operation count or energy savings because TPBP already captures the available redundancy; however, it still reduces the normalized latency to 0.86$\times$.

Fig.~\ref{fig:fig11_ablation} further presents the cumulative benefits of
the two strategies. Enabling FBP alone improves inference
speed and energy efficiency by factors of 1.41 and 1.46 over the base
design. With MBP, these gains reach 1.90$\times$ and 1.99$\times$,
respectively, or 1.35$\times$ and 1.36$\times$ over FBP alone.

\section{Conclusion}
This work presents SHARE, a hybrid CAM accelerator that matches
memory capabilities to HDC processing stages and exploits redundancy in
both encoding and querying. FBP and MBP preserve the underlying binary
results while reducing the average encoding binding and querying operation
counts by 38.7\% and 35.9\%, respectively. They further reduce encoding and
querying energy by 38.7\% and 35.5\%, respectively.
Comparisons with CAMPRO show up to 91.7\% lower
inference energy and up to 8.2$\times$ inference speedup across the
evaluated tasks.

\bibliographystyle{IEEEtran}
\bibliography{references}

\end{document}